\ifdefined\JournalPreview
  \documentclass[final,5p,times,twocolumn]{elsarticle}
\else
  \documentclass[preprint,12pt]{elsarticle}
\fi
\usepackage{amsmath,graphicx,booktabs,tikz}
\usetikzlibrary{arrows.meta}
\newlength{\SingleFigureWidth}
\newlength{\WideFigureWidth}
\AtBeginDocument{%
  \ifdefined\JournalPreview
    \setlength{\SingleFigureWidth}{\columnwidth}%
    \setlength{\WideFigureWidth}{140mm}%
  \else
    \setlength{\SingleFigureWidth}{90mm}%
    \setlength{\WideFigureWidth}{140mm}%
    \ifdim\SingleFigureWidth>\textwidth
      \setlength{\SingleFigureWidth}{\textwidth}%
    \fi
    \ifdim\WideFigureWidth>\textwidth
      \setlength{\WideFigureWidth}{\textwidth}%
    \fi
  \fi
  \typeout{Figure widths: single=\the\SingleFigureWidth; wide=\the\WideFigureWidth}%
  \typeout{Manuscript text width: \the\textwidth}%
}
\ifdefined\JournalPreview
  \newenvironment{widefigure}[1][tbp]
    {\begin{figure*}[tbp]}{\end{figure*}}
  \newenvironment{widetable}[1][tbp]
    {\begin{table*}[tbp]}{\end{table*}}
  \newcommand{\draftclearpage}{}
\else
  \newenvironment{widefigure}[1][tbp]
    {\begin{figure}[#1]}{\end{figure}}
  \newenvironment{widetable}[1][tbp]
    {\begin{table}[#1]}{\end{table}}
  \newcommand{\draftclearpage}{\clearpage}
\fi
\journal{Acta Astronautica}
\begin{document}
\begin{frontmatter}

\title{Robustness of cislunar transfers using sequences of lobe dynamics}

\author[univ1]{Shunta Oi\corref{cor1}}
\ead{oi@space.t.u-tokyo.ac.jp}
\author[univ2]{Yosuke Kawabata}
\author[univ3]{Naoki Hiraiwa}
\author[univ1]{Satoshi Ikari}
\author[univ1]{Ryu Funase}

\affiliation[univ1]{
  organization={Department of Aeronautics and Astronautics, The University of Tokyo},
  addressline={7-3-1 Hongo, Bunkyo-ku},
  city={Tokyo},
  postcode={113-8656},
  country={Japan}
}
\affiliation[univ2]{
  organization={Department of Aeronautics and Astronautics, Nagoya University},
  addressline={Furo-cho, Chikusa-ku},
  city={Nagoya},
  postcode={464-8601},
  country={Japan}
}
\affiliation[univ3]{
  organization={Department of Aeronautics and Astronautics, Yokohama National University},
  addressline={79-7 Tokiwadai, Hodogaya-ku},
  city={Yokohama},
  postcode={240-8501},
  country={Japan}
}
\cortext[cor1]{Corresponding author.}

\begin{abstract}
Low-energy transfers have been used in space missions to reduce propellant requirements by exploiting multibody dynamics.
Transfer design must also account for corrections due to navigation and maneuver execution errors.
Lobe dynamics identifies regions of phase space whose trajectories share a natural transition.
This transition is preserved if a small state error leaves the spacecraft in the same region, but the relation between region selection and correction cost has not been fully quantified.
This study investigates how selecting transfer arcs using lobe dynamics can help identify trajectories with low nominal $\Delta V$ and small corrections in flight.
We consider two transfers in the planar Earth--Moon circular restricted three-body problem (CR3BP), one from low Earth orbit (LEO) to low lunar orbit (LLO) and the other from a stable 9:2 resonant orbit to the stable manifold of an $L_1$ Lyapunov orbit.
For each set of arcs selected with or without lobe information, Monte Carlo simulations evaluate the transfer with the lowest nominal $\Delta V$.
At each correction budget examined in either case, at most two of the 50 comparison paths matched or exceeded the success probability of the lobe-based path at lower nominal $\Delta V$.
Screening arcs using a measure of lobe boundaries also revealed different tradeoffs between nominal and additional $\Delta V$ through Monte Carlo evaluation of only a few paths.
\end{abstract}

\end{frontmatter}

\section{Introduction}
Low-energy transfers use the natural dynamics of multibody systems to reduce fuel consumption.
The Genesis mission used such a transfer~\cite{lo2001genesis} to collect solar wind samples near the Sun--Earth $L_1$ point and return them to Earth~\cite{burnett2013genesis}.
Within the Earth--Moon system, ARTEMIS P1 transferred from a libration orbit around $L_2$ to one around $L_1$~\cite{folta2014stationkeeping}.
Chang'e 2 demonstrated a transfer between two dynamical systems, from lunar orbit to a Lissajous orbit around the Sun--Earth $L_2$ point~\cite{qiao2014extended}.
As the use of CubeSats in lunar exploration expands~\cite{lane2023cubesats}, low-energy transfers offer a promising way to reach target orbits with limited fuel.
The 12U CubeSat CAPSTONE used a ballistic lunar transfer to reach a near rectilinear halo orbit (NRHO) around the Moon and study its dynamics for Gateway~\cite{umansky2023capstone}.
The 6U CubeSat EQUULEUS was designed to demonstrate trajectory control on a low-energy transfer to an orbit around the Earth--Moon $L_2$ point~\cite{oguri2020equuleus}.

The stable and unstable manifolds of periodic orbits can guide low-energy transfer design in two common ways.
In one approach, trajectories on these manifolds provide transfer arcs, the unpowered segments between maneuvers.
For Genesis, the stable manifold of the Sun--Earth $L_1$ halo orbit was used to design the outbound transfer, and its unstable manifold was used to design the return to Earth~\cite{lo2001genesis}.
Manifold trajectories have also been used to connect resonant orbits in the Earth--Moon system~\cite{vaquero2014resonant}.
In another approach, the manifolds bound regions whose trajectories share the same transition.
Koon et al. used transport tubes in coupled three-body systems to construct a lunar capture trajectory~\cite{koon2001moon} and a transfer from Ganymede to Europa~\cite{koon2002jovian}.
For a transfer from low Earth orbit (LEO) to low lunar orbit (LLO), Onozaki et al. used tube boundaries to identify departure arcs that return toward Earth and arcs that enter the lunar region.
They then connected one arc from each family with a single maneuver~\cite{onozaki2017tube}.
Lobe dynamics also describes transport in terms of regions, called lobes.
On a surface of section, segments of stable and unstable manifolds bound each lobe, and the return map carries it into the next lobe in its sequence~\cite{romkedar1990transport}.
Hiraiwa et al. identified lobe sequences in the Earth--Moon system and used them to select candidate arcs for a transfer~\cite{hiraiwa2024robust}.
They represented feasible connections between these arcs as a graph and searched it for a path with low nominal $\Delta V$~\cite{hiraiwa2026transfers}.
For either approach, mission designers must consider not only the nominal $\Delta V$ but also the additional $\Delta V$ needed to correct deviations caused by navigation and maneuver execution errors.
Monte Carlo simulations have been used to estimate these correction costs for candidate ballistic lunar transfers~\cite{parrish2020operational}.
For the European Student Moon Orbiter, correction maneuvers were designed along a reference trajectory to guide the spacecraft into a lunar capture corridor~\cite{zuiani2012orbiter}.
In the LUMIO mission design, the estimated correction $\Delta V$ of each candidate trajectory was included in the optimization objective~\cite{giordano2023robust}.

For such robust transfer design, transport regions offer a way to account for small state errors before a complete transfer is defined.
The initial states associated with each transition can be identified in advance.
For example, near $L_1$ or $L_2$, trajectories just inside a transport tube pass through the opening into the neighboring region.
Trajectories just outside the tube turn back~\cite{koon2000heteroclinic}.
On a surface of section, the distance from a nominal state to the boundary of its region gives a geometric margin for that transition.
Displacements on the section smaller than this margin preserve the transition.
Designers could use these margins together with nominal maneuver costs to select transitions for a transfer.
However, nearby states in the same region can move apart as that region stretches during transport~\cite{beigie1991stretching}.
Therefore, reaching the intended region alone does not determine the additional $\Delta V$ needed to meet the mission targets.

This study investigates how selecting transfer arcs from known transport regions can help identify low-energy trajectories with low nominal $\Delta V$ and small corrections in flight.
We focus on transport regions identified using lobe dynamics in the planar Earth--Moon circular restricted three-body problem~\cite{hiraiwa2024robust,hiraiwa2026transfers}.
The tube-based designs described above~\cite{koon2001moon,koon2002jovian,onozaki2017tube} use transport structures identified in two three-body systems.
In contrast, the lobe sequences considered here allow us to examine the relation between transport geometry and correction cost within a single dynamical system.
Feasible connections between arcs from these lobe sequences form a graph that can be searched for alternative paths~\cite{hiraiwa2026transfers,dasstuart2020rapid}.
The same set of candidate arcs can be used to design transfers with different departure and arrival orbits~\cite{oshima2025graph}.
We consider transfers from LEO to LLO and from a stable 9:2 resonant orbit to the stable manifold of an $L_1$ Lyapunov orbit.
In both cases, designs based on lobe sequences and those generated from randomly sampled initial states are evaluated under the same error model.
For individual arcs, the two approaches are compared in terms of robustness.
We then assess how well lobe geometry can distinguish more robust arcs from less robust ones within each lobe sequence.
In both analyses, Monte Carlo simulations estimate the probability of a successful correction within a given $\Delta V$ budget.
For each transfer case, the path with the lowest nominal $\Delta V$ is selected from each graph.
The selected paths are compared in terms of nominal $\Delta V$ and the probability of completing the transfer within a given additional $\Delta V$ budget.
To explore the tradeoff between nominal and additional $\Delta V$, we vary the geometric threshold for arc selection in the lobe graph.

\section{Lobe Dynamics and Sequence Construction}
\label{sec:lobe_dynamics}
This section defines the dynamical model and the sequence sets used at both levels of analysis.
We first describe transport by lobe dynamics, following Hiraiwa et al.~\cite{hiraiwa2024robust,hiraiwa2026transfers}.
We then construct representative ballistic trajectories for the aware and unaware sets.

\subsection{Dynamical Model}
\label{sec:dynamical_model}
The spacecraft is modeled as a massless particle in the planar Earth--Moon circular restricted three-body problem (CR3BP).
The Earth and Moon move on circular orbits about their barycenter.
We use a rotating frame centered at the barycenter, with the $x$ axis directed from the Earth to the Moon.
The Earth--Moon distance, total mass, and mean motion are normalized to unity.
The mass parameter $\mu$ is the Moon's fraction of the total mass. We use $\mu=0.0121509$ and an Earth--Moon distance of $384400$ km.
The Earth and Moon are located at $(-\mu,0)$ and $(1-\mu,0)$, respectively.
The equations of motion are
\begin{equation}
 \ddot{x}-2\dot{y}=\frac{\partial U}{\partial x},\qquad
 \ddot{y}+2\dot{x}=\frac{\partial U}{\partial y},
 \label{eq:cr3bp}
\end{equation}
where
\begin{align}
 U(x,y)&=\frac{x^2+y^2}{2}+\frac{1-\mu}{r_1}
       +\frac{\mu}{r_2}+\frac{\mu(1-\mu)}{2},\label{eq:potential}\\
 r_1&=\sqrt{(x+\mu)^2+y^2},\qquad
 r_2=\sqrt{(x-1+\mu)^2+y^2}.\label{eq:distances}
\end{align}
Here, $r_1$ and $r_2$ are the distances from the Earth and Moon, respectively, and dots denote derivatives with respect to nondimensional time.
The model possesses one integral of motion, the Jacobi constant $C_J$, which is defined as
\begin{equation}
 C_J=2U-(\dot{x}^2+\dot{y}^2).
 \label{eq:jacobi}
\end{equation}
The state is $\boldsymbol{x}=(x,y,\dot{x},\dot{y})^{\mathsf{T}}$.
Following Hiraiwa et al.~\cite{hiraiwa2026transfers}, we set $C_J=3.16$ for the nominal sequence arcs.
At this value, the neck around the Earth--Moon $L_1$ point is open, allowing transport between the Earth and Moon regions.

\subsection{Resonant Orbits and the Periapsis Poincar\'e Map}
\label{sec:poincare_map}
Resonant orbits in the CR3BP are useful for trajectory design because their stable and unstable manifolds can provide natural connections between resonances~\cite{vaquero2014resonant,anderson2021tour,kumar2026cislunar}.
The resonance ratio $p{:}q$ denotes approximately $p$ spacecraft revolutions during $q$ lunar revolutions~\cite{vaquero2014resonant}.
For the method based on lobe dynamics examined here, we use the unstable $7{:}2$ and $3{:}1$ Earth-centered resonant orbits considered by Hiraiwa et al.~\cite{hiraiwa2026transfers}.

This method focuses on the stable and unstable manifolds of these periodic orbits.
Their geometry is complex in position space, so we use a periapsis Poincar\'e map to examine their intersections in phase space~\cite{hiraiwa2026transfers}.
The section is defined at Earth periapsis by $\dot{r}_1=0$ and $\ddot{r}_1>0$.
We consider prograde motion with elliptic osculating elements about the Earth.

To describe the periapsis states, we compute the osculating orbital elements from the Earth-centered inertial state.
The corresponding Delaunay elements are~\cite{vallado2013fundamentals}
\begin{equation}
 \begin{aligned}
 l_d&=M,\qquad g_d=\omega,\\
 L_d&=\sqrt{(1-\mu)a},\qquad G_d=\sqrt{(1-\mu)a(1-e^2)},
 \end{aligned}
 \label{eq:delaunay_G}
\end{equation}
where $M$ is the mean anomaly, and $a$ and $e$ are the nondimensional osculating semimajor axis and eccentricity about the Earth.
The argument of periapsis $\omega$ is measured from the Earth-to-Moon direction in the rotating frame.
Here, $G_d$ is the magnitude of the Earth-centered specific angular momentum.

At periapsis, $l_d=0$, and the prescribed $C_J$ determines $L_d$ for the chosen $(g_d,G_d)$.
The section can therefore be represented in the $(g_d,G_d)$ plane.
The next periapsis defines the return map $F$ on this section.

\subsection{Lobe Dynamics and Lobe Sequences}
\label{sec:lobe_sequences}
On the periapsis Poincar\'e section, stable and unstable manifolds of resonant orbits can intersect.
A lobe is a region enclosed by segments of these manifolds~\cite{romkedar1990transport}.
We denote one such lobe by $\mathcal{L}$.
The resonant orbits, their manifolds, and the lobe boundaries are constructed following the procedure in Ref.~\cite{hiraiwa2026transfers}.

\begin{figure}[tbp]
 \centering
 \includegraphics[width=\SingleFigureWidth]{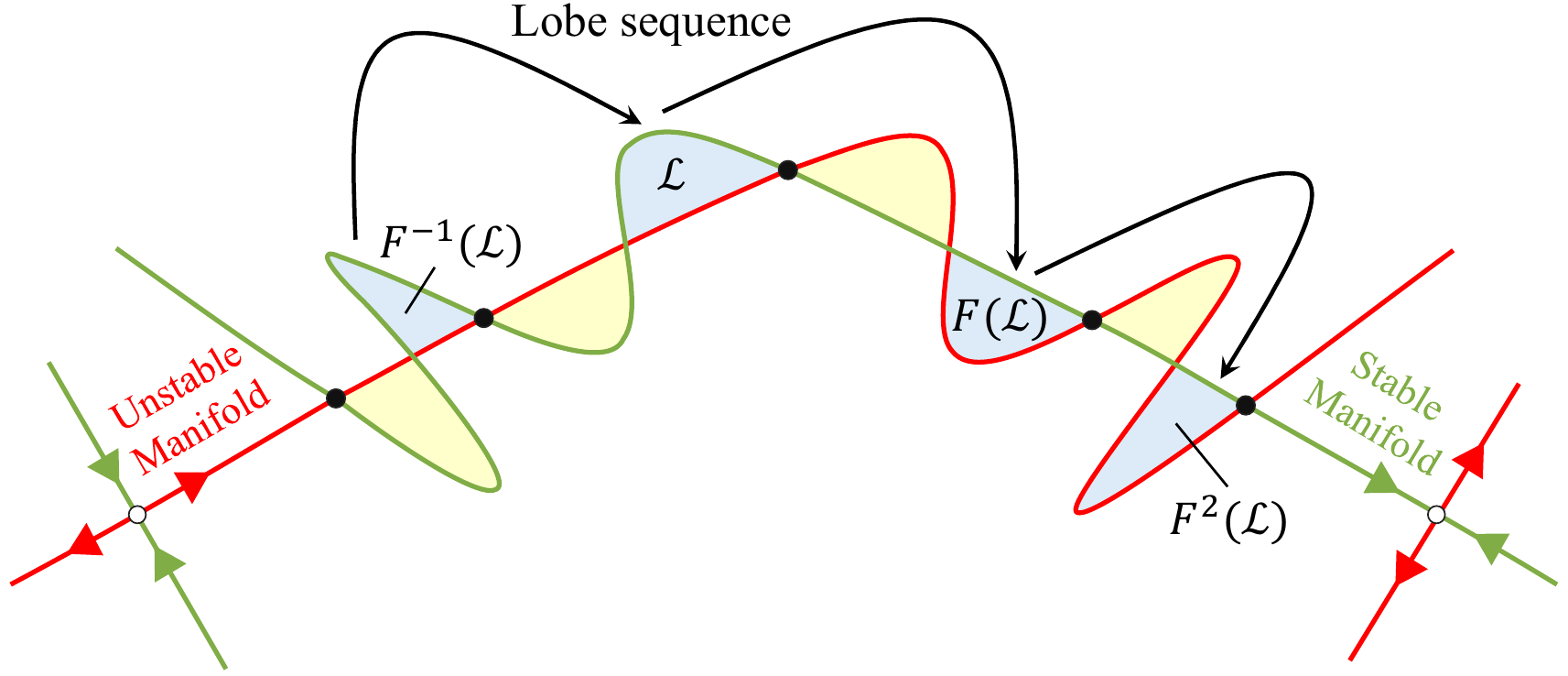}
 \caption{Schematic of a lobe $\mathcal{L}$ and its forward and backward images under the return map $F$.}
 \label{fig:lobe_transport}
\end{figure}

The return map $F$ propagates each point in $\mathcal{L}$ to its next Earth periapsis.
Applying $F$ to all points in the lobe gives the next lobe, $F(\mathcal{L})$.
The lobe can stretch and change shape during this mapping.
Figure~\ref{fig:lobe_transport} illustrates this transport of a region through its forward and backward images.

Repeated forward and backward mappings form a \emph{lobe sequence}~\cite{hiraiwa2024robust},
\[
 \ldots,\ F^{-1}(\mathcal{L}),\ \mathcal{L},\ F(\mathcal{L}),\ldots,
\]
where the required returns exist.
We use $X$ to label a sequence and $k$ to index its lobes in the direction of forward propagation.
The $k$th lobe is denoted by $\mathcal{L}_{X,k}$, so that $\mathcal{L}_{X,k+1}=F(\mathcal{L}_{X,k})$.

A lobe sequence is a sequence of regions, not a single trajectory.
An initial point inside one lobe generates a ballistic trajectory through successive lobes under the same return map, as long as the required returns exist.
No maneuvers are needed between these returns.

\subsection{Lobe-Aware Sequences}
\label{sec:node_selection}
The \emph{aware} set uses eight lobe sequences, labeled A--H.
Following the effective-lobe selection in Refs.~\cite{hiraiwa2024robust,hiraiwa2026transfers}, we retain a consecutive window of lobes whose radius exceeds a common threshold.
For lobe $\mathcal{L}_{X,k}$, we measure the radius as
\begin{equation}
 r_{X,k}=\min_{\boldsymbol{b}\in\partial\mathcal{L}_{X,k}}
          |\boldsymbol{b}-\boldsymbol{c}_{X,k}|,
 \label{eq:radius_estimate}
\end{equation}
where $\boldsymbol{b}$ ranges over the lobe boundary and $\boldsymbol{c}_{X,k}$ is the area centroid in the $(g_d,G_d)$ coordinates.
Here, $|\cdot|$ denotes the Euclidean norm in these coordinates.
Angular coordinates are unwrapped locally before the centroid is calculated.
We retain lobes satisfying
\begin{equation}
 r_{X,k}>r_L^*,\qquad r_L^*=10^{-4}.
 \label{eq:radius_threshold}
\end{equation}
The radius is defined only when the boundary is valid and the centroid is inside the lobe.
Its value is the shortest distance from the centroid to the lobe boundary.

Starting from an identified lobe in each sequence, we propagate its boundary in both time directions.
In each direction, the retained window ends at the first lobe for which $r_{X,k}\leq r_L^*$ or the radius is undefined.
Their families and node counts are listed in Table~\ref{tab:sequence_counts}.
After selection, each window is reindexed from 1 to $N_X$.

We choose the centroid of the central retained lobe, with index $k_c=\lceil N_X/2\rceil$, as the seed for the representative trajectory.
Propagating this point forward and backward gives the node sequence
\begin{equation}
 \boldsymbol{z}_{X,k}=(g_{d,X,k}^{*},G_{d,X,k}^{*})^{\mathsf T},
 \qquad \boldsymbol{z}_{X,k+1}=F(\boldsymbol{z}_{X,k}).
 \label{eq:sequence_nodes}
\end{equation}
These nodes are successive returns of one ballistic trajectory, not independently calculated centroids of all lobes.
The radius criterion uses each lobe's centroid, whereas the representative trajectory is defined by the central centroid alone.
For $i<j$, $(X,i,j)$ denotes the ballistic arc along lobe sequence $X$ from its $i$th representative point $\boldsymbol{z}_{X,i}$ to its $j$th representative point $\boldsymbol{z}_{X,j}$.

\begin{table}[tbp]
 \caption{Retained aware sequences with the centroid-based radius condition $r_{X,k}>r_L^*=10^{-4}$.}
 \label{tab:sequence_counts}
 \centering
 \begin{tabular}{lrr}
  \toprule
  Sequence & Resonant family & Node indices \\
  \midrule
  A & $7{:}2$ & $1$--$24$ \\
  B & $7{:}2$ & $1$--$24$ \\
  C & $3{:}1$ & $1$--$16$ \\
  D & $3{:}1$ & $1$--$16$ \\
  E & $3{:}1$ & $1$--$15$ \\
  F & $3{:}1$ & $1$--$14$ \\
  G & $3{:}1$ & $1$--$14$ \\
  H & $3{:}1$ & $1$--$15$ \\
  \bottomrule
 \end{tabular}
\end{table}

Figure~\ref{fig:node_sets}(a) shows the retained lobe shapes and the selected nodes on the periapsis Poincar\'e section.

\subsection{Lobe-Unaware Sequences}
\label{sec:unaware_sequences}
The \emph{unaware} sets are constructed without using lobe boundaries or radii to select their nodes.
For each unaware set, eight independent seed points are sampled uniformly from
\begin{equation}
 -\pi\leq g_d<\pi,\qquad 0.2\leq G_d<0.8.
 \label{eq:unaware_domain}
\end{equation}
This range is chosen to include most of the periapsis passages obtained by numerical propagation of trajectories, shown as gray points in Fig.~\ref{fig:node_sets}.
Each sampled seed point is converted to a prograde elliptic periapsis state consistent with the prescribed Jacobi constant ($C_J=3.16$).
Seed points for which this conversion fails are resampled.
The seeds are sorted by $G_d$ and labeled A--H within that set.
Each seed is propagated for eight periapsis returns forward in time and eight backward in time using the same ballistic return map as in Section~\ref{sec:node_selection}.
If propagation fails before these returns are completed, the sequence is extended in the opposite direction to obtain 17 nodes, including the seed, along one ballistic trajectory.
Each unaware set therefore contains 136 sequence nodes, compared with the 138 nodes in the aware set.
The labels A--H in an unaware set do not identify the lobe families of Table~\ref{tab:sequence_counts}.
We randomly generate 50 unaware sets, each containing eight sequences, and number them from 1 to 50.
Figure~\ref{fig:node_sets}(b) shows the distribution of 136 nodes on the periapsis section for unaware set~1.

\begin{widefigure}[tbp]
 \centering
 \makebox[\WideFigureWidth][c]{%
\begin{minipage}[t]{\dimexpr(\WideFigureWidth-4mm)/2\relax}
  \centering
  \includegraphics[width=\linewidth]{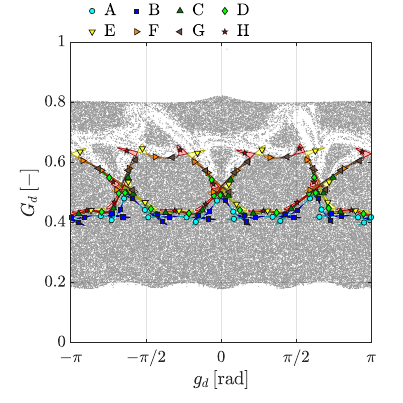}
  \par\smallskip
  {\fontsize{8}{10}\selectfont (a) Aware\par}
\end{minipage}\hspace{4mm}%
\begin{minipage}[t]{\dimexpr(\WideFigureWidth-4mm)/2\relax}
  \centering
  \includegraphics[width=\linewidth]{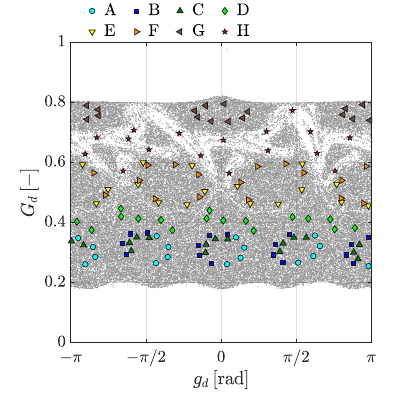}
  \par\smallskip
  {\fontsize{8}{10}\selectfont (b) Unaware set 1\par}
\end{minipage}%
}
 \caption{Sequence nodes on the periapsis Poincar\'e map: (a) the aware set with 138 nodes and the retained lobes shown as filled regions; (b) the unaware set~1 with 136 nodes. Gray dots are periapsis passages at $C_J=3.16$.}
 \label{fig:node_sets}
\end{widefigure}

Both constructions use the same dynamics and produce representative nodes along ballistic trajectories.
They differ in how the seeds and propagation windows are selected.

We compare the aware and unaware sets through local and trajectory analyses to assess the benefits and limitations of sequence selection based on lobe dynamics.
The local analysis examines the robustness of ballistic arcs within individual sequences, whereas the trajectory analysis evaluates the balance between nominal $\Delta V$ and the robustness of complete transfers.
These transfers connect departure and arrival orbits by combining ballistic arcs from different sequences through impulsive maneuvers.
The graph construction and path search used to connect these arcs are described in Section~\ref{sec:trajectory_analysis}.

\section{Local Robustness Analysis}
\label{sec:local_analysis}
The local analysis evaluates how the choice of entry and exit within one ballistic sequence affects robustness to initial state errors.
The aware and unaware sequences are evaluated using reference exit arcs constructed by the same procedure.
For the aware set, it also examines whether lobe geometry explains the variation in robustness.
This analysis does not require connections between sequences or to boundary orbits.

\subsection{Local Robustness Evaluation}
\label{sec:local_evaluation}
\label{sec:uncertainty_model}
We add small errors to the initial state and calculate the corrective $\Delta V$.
Local robustness measures the probability that this correction stays within a given maneuver budget.
Figure~\ref{fig:local_evaluation_geometry} illustrates the evaluation procedure for a ballistic arc $(X,i,j)$ with $i<j$.
The figure shows the aware case with lobe boundaries, but the same evaluation procedure applies to unaware sequences.

\begin{widefigure}[tbp]
 \centering
 \includegraphics[width=\WideFigureWidth]{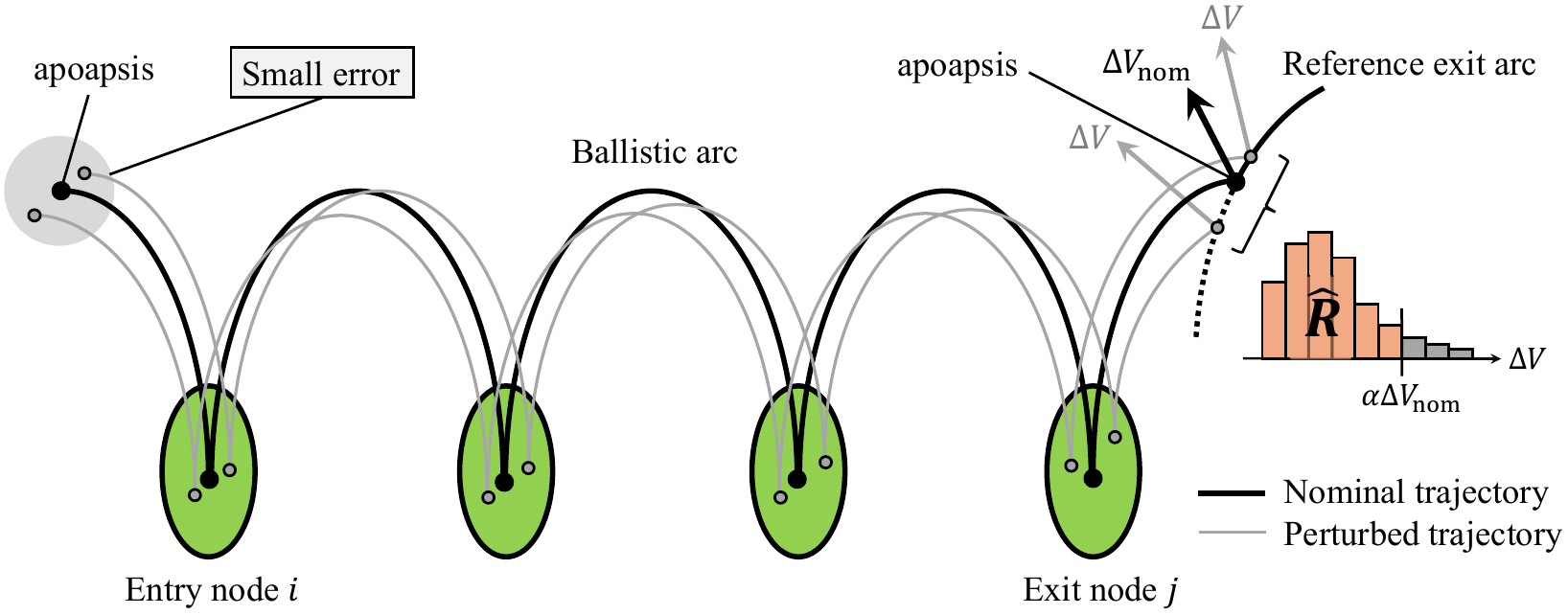}
 \caption{Local robustness evaluation along an aware sequence.}
 \label{fig:local_evaluation_geometry}
\end{widefigure}

To model a sequence change locally, we construct a reference exit arc for both the aware and unaware sets.
Following Hiraiwa et al.~\cite{hiraiwa2024robust,hiraiwa2026transfers}, we consider nominal connections between lobe sequences at a common Jacobi constant.
At the apoapsis following node $j$, we apply a nominal impulse of magnitude $\Delta V_{\mathrm{nom}}$.
This impulse changes the direction of the rotating-frame velocity but not its magnitude, so the Jacobi constant remains at $C_J=3.16$.
Of the two rotation directions, we select the one giving the larger outward radial velocity change.
The resulting trajectory defines the reference exit arc.

Each trial starts at the apoapsis immediately before node $i$.
We assume that the spacecraft enters the ballistic arc after a maneuver from a preceding arc.
The initial state perturbations account for both navigation errors and execution errors in that maneuver.
Independent position and velocity perturbations are sampled as
\begin{equation}
 \delta\boldsymbol{r}\sim\mathcal{N}\!\left(\boldsymbol{0},\frac{\sigma_r^2}{2}I\right),
 \qquad
 \delta\boldsymbol{v}\sim\mathcal{N}\!\left(\boldsymbol{0},\frac{\sigma_v^2}{2}I\right).
 \label{eq:state_uncertainty}
\end{equation}
Here, $\sigma_r$ and $\sigma_v$ are the root-mean-square magnitudes of the in-plane position and velocity errors, respectively.
The perturbed states may have Jacobi constants different from the nominal value.

The perturbed state is propagated along the selected ballistic arc.
We search for intersections with the reference exit arc between the periapsis passages corresponding to nodes $j$ and $j+1$.
At each intersection, we calculate the impulse needed to match the reference velocity.
Among valid connections, we select the one requiring the smallest velocity change.

Let $\Delta V$ denote the corrective impulse magnitude required to connect to the reference exit arc.
If no valid connection is found, we set $\Delta V=+\infty$.
The local robustness and its Monte Carlo estimate are
\begin{equation}
 \begin{aligned}
 R&=\Pr(\Delta V\leq\alpha\Delta V_{\mathrm{nom}}),\\
 \widehat R
 &=\frac{1}{N_{\mathrm{MC}}}\sum_{n=1}^{N_{\mathrm{MC}}}
   \boldsymbol{1}\{\Delta V^{(n)}\leq\alpha\Delta V_{\mathrm{nom}}\}.
 \end{aligned}
 \label{eq:local_robustness}
\end{equation}
The criterion measures the probability of connecting to the reference exit arc within the prescribed maneuver budget.
Unless otherwise stated, we use $\alpha=1.10$, allowing 10\% above the nominal impulse.

Table~\ref{tab:local_conditions} lists the evaluation conditions.
The aware--unaware comparison uses the medium error level and $\Delta V_{\mathrm{nom}}=5$ m/s.
For the geometric analysis, each error level is combined with each of $\Delta V_{\mathrm{nom}}=1$, $5$, and $10$ m/s.
We use these nine conditions to test whether lobe geometry explains robustness across different error magnitudes and nominal maneuver magnitudes.
We used the uncertainties reported for CAPSTONE~\cite{caudill2025navigation} as a reference for the navigation errors.
The three levels of $\sigma_r$ and $\sigma_v$ represent approximate initial error scales that also account for errors in the preceding maneuver.

\begin{table}[tbp]
 \caption{Local evaluation conditions. Each error level is combined with $\Delta V_{\mathrm{nom}}\in\{1,5,10\}$ m/s for the geometric analysis. The medium level with $\Delta V_{\mathrm{nom}}=5$ m/s is used for the principal aware--unaware comparison.}
 \label{tab:local_conditions}
 \centering
 \begin{tabular}{lrrr}
  \toprule
  Error level & $\sigma_r$ (km) & $\sigma_v$ (m/s) & Trials per pair \\
  \midrule
  Small & 0.1 & 0.1 & 1000 \\
  Medium & 0.3 & 0.2 & 1000 \\
  Large & 1.0 & 0.5 & 1000 \\
  \bottomrule
 \end{tabular}
\end{table}

For the aware--unaware comparison, we use evaluated pairs with a feasible exit maneuver in the absence of state errors.
For each sequence, we calculate the mean and variance of $\widehat R$ over these pairs.
We average the sequence means and variances separately, giving each sequence equal weight.
The resulting quantities, $\overline R$ and $\overline V$, describe the average robustness and the variation among ballistic arcs within sequences.
We compare both quantities from the aware set with those from the 50 unaware sets.

\subsection{Geometric Descriptors}
\label{sec:geometric_descriptors}
\begin{figure}[tbp]
 \centering
 \includegraphics[width=\SingleFigureWidth]{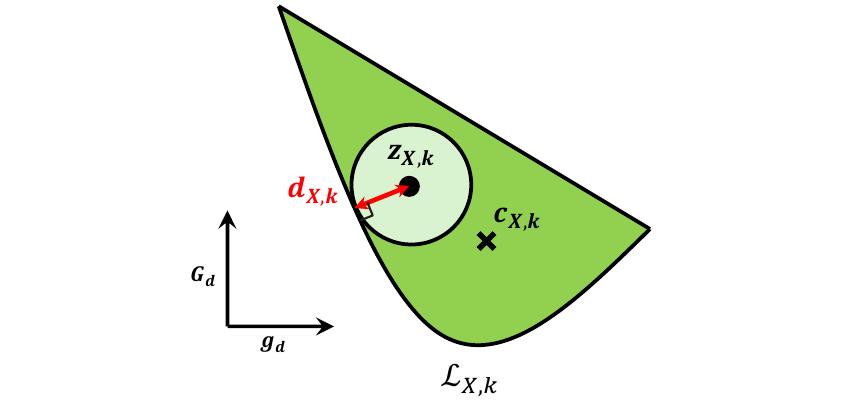}
 \caption{Definition of the geometric margin $d_{X,k}$ within lobe $\mathcal{L}_{X,k}$.}
 \label{fig:lobe_margin_definition}
\end{figure}

The geometric margin motivating lobe-based design~\cite{hiraiwa2024robust,hiraiwa2026transfers} suggests that the placement of the entry and exit nodes may affect correction cost.
We examine descriptors of the retained boundaries about the actual ballistic representative nodes.
Therefore, the measuring point is $\boldsymbol{z}_{X,k}=(g_{d,X,k}^{*},G_{d,X,k}^{*})^{\mathsf T}$, rather than the centroid of each lobe used in Eq.~\eqref{eq:radius_estimate}.
Using the $(g_d,G_d)$ coordinates, we calculate the geometric margin $d_{X,k}$ as the minimum distance from this point to the lobe boundary,
\begin{equation}
 d_{X,k}=\min_{\boldsymbol{b}\in\partial\mathcal{L}_{X,k}}
          |\boldsymbol{b}-\boldsymbol{z}_{X,k}|.
 \label{eq:margin_2d}
\end{equation}
Figure~\ref{fig:lobe_margin_definition} illustrates the definition of $d_{X,k}$.

The change in this margin along a sequence may contain information about the transport of errors.
Near a hyperbolic resonant orbit, forward propagation locally contracts stable-manifold segments and expands unstable-manifold segments, approximately exponentially. Backward propagation reverses these changes~\cite{beigie1991stretching}.
At fixed $C_J$, the return map preserves area~\cite{meiss2015turnstiles}.
A lobe can therefore become narrow, widen, and then narrow in a different direction as it is transported.
Even if stretching continues along one direction, the minimum distance from the nominal point can first increase and then decrease.
The direction that determines this distance may change, so similar entry and exit margins do not necessarily mean that the deformation has been reversed.

For a ballistic arc $(X,i,j)$, define its largest margin as
\begin{equation}
 d_{X,\max}=\max_{i\leq k\leq j}d_{X,k}.
 \label{eq:descriptor_endpoints}
\end{equation}
Consider a simple area-preserving deformation in which the narrow direction changes near this maximum.
The ratios $d_{X,\max}/d_{X,i}$ and $d_{X,\max}/d_{X,j}$ then approximate stretching factors before and after the change.
If stretching continues along the same direction, these factors multiply.
We use the inverse square root of their product as the first geometric descriptor:
\begin{equation}
 Q_1(X,i,j)
 =\left(\frac{d_{X,\max}}{d_{X,i}}
         \frac{d_{X,\max}}{d_{X,j}}\right)^{-1/2}
 =\frac{\sqrt{d_{X,i}d_{X,j}}}{d_{X,\max}}.
 \label{eq:Q1}
\end{equation}
Errors introduced before entry are carried to the exit by the ballistic dynamics.
If stretching increases their spread, the required corrective impulse can also increase.
More trials may then exceed the maneuver budget in Eq.~\eqref{eq:local_robustness}, reducing $R$.
This motivates testing the association between $Q_1$ and local robustness.

To determine which part of $Q_1$ is useful, we also consider six alternative descriptors.
$Q_2$ and $Q_3$ use the larger and smaller endpoint margins separately, while $Q_4$ and $Q_5$ distinguish entry from exit.
$Q_6$ uses the mean margin along the arc, and $Q_7$ uses its minimum.
All seven descriptors have the same denominator, $d_{X,\max}$, so they compare different summaries of the margins against the same reference value.
Table~\ref{tab:geometric_descriptors} gives their definitions.
For valid intervals, all candidates lie between zero and one.

\begin{widetable}[tbp]
 \caption{Seven geometric descriptors constructed from the minimum boundary distance at the ballistic representative points. $\overline d_{X}$ and $d_{X,\min}$ are the mean and minimum of $d_{X,k}$ over $i\leq k\leq j$.}
 \label{tab:geometric_descriptors}
 \centering
 \begin{tabular}{lll}
  \toprule
  Descriptor & Definition & Margin information \\
  \midrule
  $Q_1$ & $\sqrt{d_{X,i}d_{X,j}}/d_{X,\max}$ & Balanced endpoint ratio \\
  $Q_2$ & $\max(d_{X,i},d_{X,j})/d_{X,\max}$ & Larger endpoint ratio \\
  $Q_3$ & $\min(d_{X,i},d_{X,j})/d_{X,\max}$ & Smaller endpoint ratio \\
  $Q_4$ & $d_{X,i}/d_{X,\max}$ & Entry margin ratio \\
  $Q_5$ & $d_{X,j}/d_{X,\max}$ & Exit margin ratio \\
  $Q_6$ & $\overline d_{X}/d_{X,\max}$ & Interval average ratio \\
  $Q_7$ & $d_{X,\min}/d_{X,\max}$ & Interval bottleneck ratio \\
  \bottomrule
 \end{tabular}
\end{widetable}

To assess how well the descriptors explain local robustness, we calculate Spearman rank correlations~\cite{spearman1904association} between $\widehat R$ and each of $Q_1,\ldots,Q_7$.
We calculate these correlations separately for each aware sequence under each of the nine conditions in Table~\ref{tab:local_conditions}.
For each sequence and condition, all seven correlations use the same evaluated pairs with valid geometric scores.

\subsection{Local Robustness of Aware and Unaware Sequences}
\label{sec:local_comparison_results}

Figures~\ref{fig:local_R_aware} and~\ref{fig:local_R_unaware1} compare the local robustness distributions of the aware set and the unaware set~1.

The aware maps show localized patches or bands of low robustness in all eight sequences.
In sequences E and H, ballistic arcs that enter near the beginning of the sequence and exit near its end tend to have low robustness. The other sequences show a similar tendency. In addition, they contain arcs with relatively low robustness that enter near the beginning and exit near the middle, or enter near the middle and exit near the end.
The unaware example shows a different distribution in each sequence, without a common pattern across A--H.
Sequences A and E have high robustness over most pairs, whereas H contains broad regions of low robustness.
Sequences D and G contain both higher and lower robustness regions.

\begin{widefigure}[htbp]
 \centering
 \makebox[\linewidth][c]{\includegraphics[width=140mm]{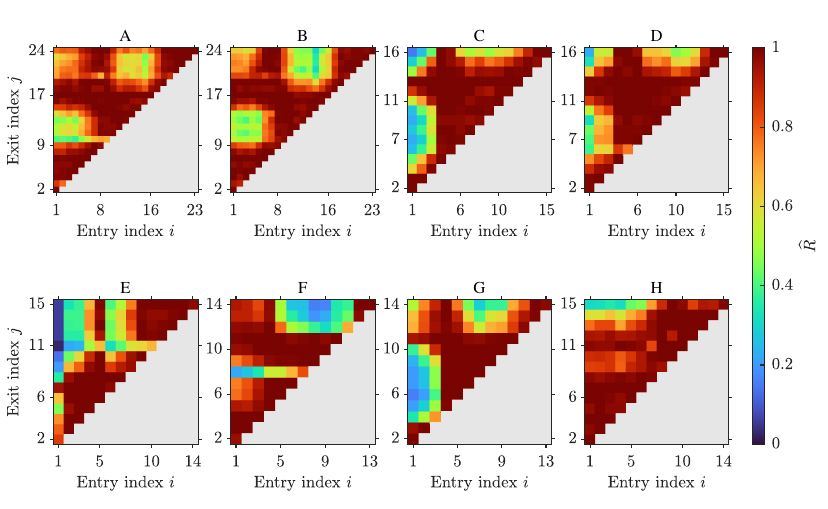}}
 \caption{Estimated local robustness $\widehat R$ across entry--exit pairs in sequences A--H of the aware set.}
 \label{fig:local_R_aware}
\end{widefigure}

\begin{widefigure}[htbp]
 \centering
 \makebox[\linewidth][c]{\includegraphics[width=140mm]{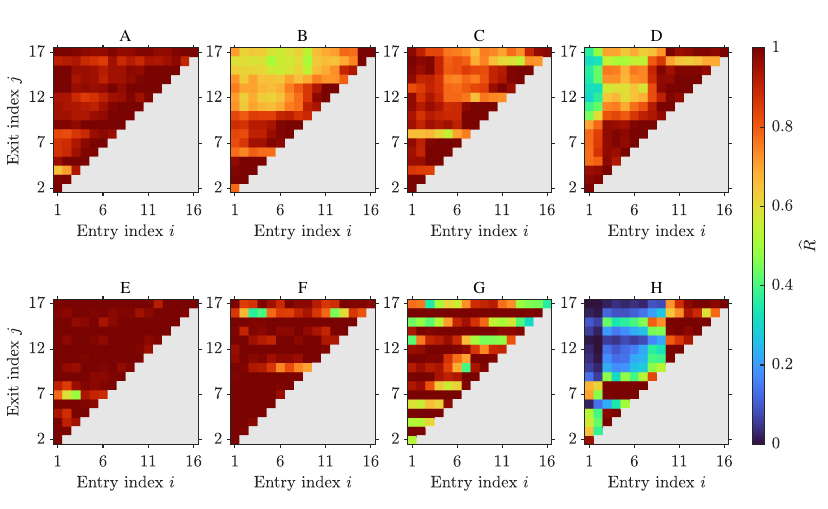}}
 \caption{Estimated local robustness $\widehat R$ across entry--exit pairs in sequences A--H of the unaware set~1.}
 \label{fig:local_R_unaware1}
\end{widefigure}

\begin{figure}[htbp]
 \centering
 \makebox[\linewidth][c]{%
\begin{minipage}[t]{45mm}
  \centering
  \includegraphics[width=\linewidth]{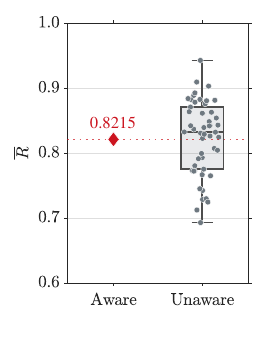}
  \par\smallskip
  {\fontsize{8}{10}\selectfont (a) Mean local robustness\par}
\end{minipage}%
\begin{minipage}[t]{45mm}
  \centering
  \includegraphics[width=\linewidth]{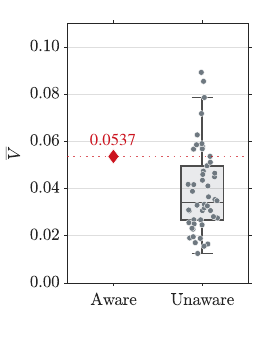}
  \par\smallskip
  {\fontsize{8}{10}\selectfont (b) Mean within-sequence variance\par}
\end{minipage}%
 }
 \caption{(a) Average local robustness $\overline R$ and (b) mean within-sequence variance $\overline V$ for the aware set and 50 unaware sets.}
 \label{fig:local_R_summary}
\end{figure}

The aware set has $\overline R=0.8215$, which lies within the interquartile range of the unaware values in Fig.~\ref{fig:local_R_summary}(a).
Of the 50 unaware sets, 31 have a higher average robustness.
Thus, the aware set does not show an advantage in average local robustness.

The aware set has $\overline V=0.0537$, exceeding the values of 39 of the 50 unaware sets and lying above their upper quartile in Fig.~\ref{fig:local_R_summary}(b).
Thus, the variation within aware sequences is greater than in most, but not all, unaware sets.

The larger variance of the aware set is not a robustness advantage by itself.
Rather, it indicates that robustness should not be assigned uniformly to an entire lobe sequence: the entry and exit nodes must also be selected appropriately.
This finding motivates the following analysis of whether lobe geometry can explain the differences among intervals and guide their selection.

\draftclearpage

\subsection{Association between Lobe Geometry and Local Robustness}
\label{sec:local_geometry_results}
We first compare the entry and exit $(g_d,G_d)$ projections of the perturbed states with the corresponding reference lobes at $C_J=3.16$.
Averaged over all 1184 ballistic arcs, the fractions of samples inside the reference lobes at both entry and exit are 100.00\%, 99.99\%, and 99.87\% for the small, medium, and large error levels, respectively.
Thus, nearly all sampled endpoints lie within the nominal lobe transport regions when projected onto this section.

Figure~\ref{fig:local_margin_profiles} shows the profiles of geometric margins along the aware sequences.
The margins vary substantially even within a single sequence.
The ratio of the largest to the smallest $d_{X,k}$ ranges from 4.2 to 14.6 across sequences A--H.
In sequences A, B, C, D, F, and G, two widely separated peaks divide the profile into regions of relatively small margins near the beginning, middle, and end of each sequence.
Sequences E and H also have two peaks, but these occur at nearby indices.
Therefore, their larger margins are concentrated around the middle of the sequence, while smaller margins occur near both ends.

\begin{widefigure}[htbp]
 \centering
 \includegraphics[width=\WideFigureWidth]{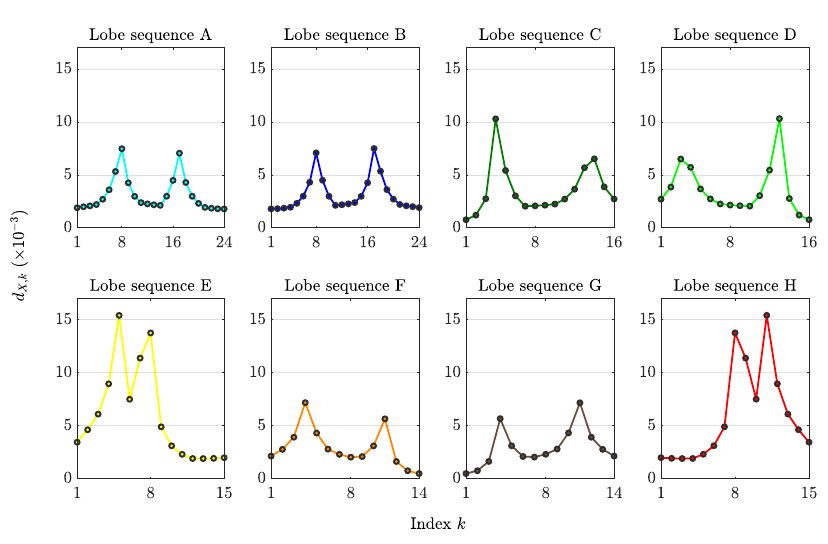}
 \caption{Minimum boundary distance $d_{X,k}$ along the eight aware sequences.}
 \label{fig:local_margin_profiles}
\end{widefigure}

Figure~\ref{fig:local_Q_R_correlations} compares the associations between the seven descriptors and local robustness.
For $Q_1$, the mean Spearman correlation across the eight sequences and nine conditions is 0.743, and the median is 0.768.
It has the highest mean correlation among the seven candidates in every condition.
The corresponding overall means for the entry-only descriptor $Q_4$ and the exit-only descriptor $Q_5$ are 0.542 and 0.581, respectively.
Also, $Q_1$ shows relatively small variation in correlation across the eight sequences.
Its standard deviation is lower than those of $Q_3$, $Q_4$, $Q_6$, and $Q_7$ in all nine conditions, although it is not consistently lower than those of $Q_2$ and $Q_5$.
Therefore, combining the two endpoint margins gives a descriptor that is strongly associated with $\widehat R$ and helps explain variations in local robustness within the different sequences.

\begin{widefigure}[htbp]
 \centering
 \makebox[\linewidth][c]{\includegraphics[width=140mm]{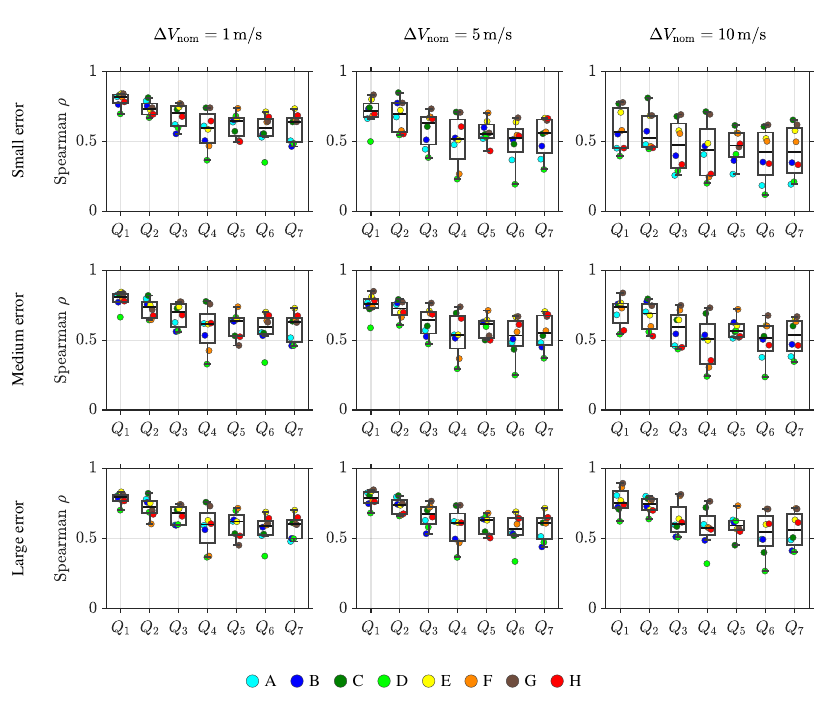}}
 \caption{Spearman rank correlations between $Q_1,\ldots,Q_7$ and estimated local robustness $\widehat R$ across nine evaluation conditions.}
 \label{fig:local_Q_R_correlations}
\end{widefigure}

\begin{figure}[htbp]
 \centering
 \includegraphics[width=\SingleFigureWidth]{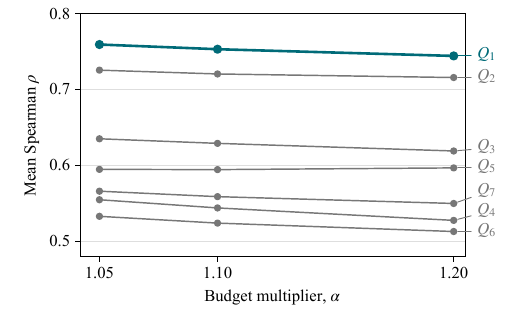}
 \caption{Sensitivity of the mean Spearman rank correlation to the maneuver budget $\alpha\Delta V_{\mathrm{nom}}$ for medium errors and $\Delta V_{\mathrm{nom}}=5$ m/s.}
 \label{fig:local_alpha_sensitivity}
\end{figure}

For the medium error level and $\Delta V_{\mathrm{nom}}=5$ m/s, Figure~\ref{fig:local_alpha_sensitivity} shows that $Q_1$ has the highest mean Spearman correlation at all three budget multipliers, $\alpha=1.05$, $1.10$, and $1.20$.
The same result holds for the other eight evaluation conditions.

The observed correlations support using $Q_1$ to screen ballistic
arcs from their geometry under the conditions examined here.
These correlations alone do not establish the deformation mechanism
proposed in Section~\ref{sec:geometric_descriptors}.
Section~\ref{sec:trajectory_analysis} applies this screening to
transfer design and evaluates the selected trajectories by
Monte Carlo simulation.
\draftclearpage

\section{Trajectory Robustness Analysis}
\label{sec:trajectory_analysis}
Errors at one sequence change can affect later maneuvers. We therefore evaluate complete transfers, including departure and arrival, and examine the tradeoff between nominal $\Delta V$ and correction cost.

\subsection{Trajectory Design}
\subsubsection{Graph Construction}
\label{sec:edges}
The sequence sets in Section~\ref{sec:lobe_dynamics} define directed graphs $\mathcal{G}=(\mathcal{V},\mathcal{E})$.
Each node is a periapsis state in the rotating frame. Edges between consecutive nodes on a sequence are ballistic.
For node pairs on different sequences (A--H), we test both directions. We propagate the source state forward and the destination state backward over their adjacent periapsis intervals.
At a position intersection, the required impulse is
\begin{equation}
 \Delta V_e=|\boldsymbol{v}^{+}-\boldsymbol{v}^{-}|.
 \label{eq:edge_cost}
\end{equation}
At fixed $C_J$, the speeds are equal at the intersection, but the directions can differ. If several intersections exist, the smallest-cost connection is retained.
In both transfer cases, the constraint $\Delta V_e \leq 200$ m/s applies to connections between sequences.
This limit narrows the search by excluding costly connections.

\begin{figure}[tbp]
 \centering
 \makebox[\linewidth][c]{\includegraphics[width=90mm]{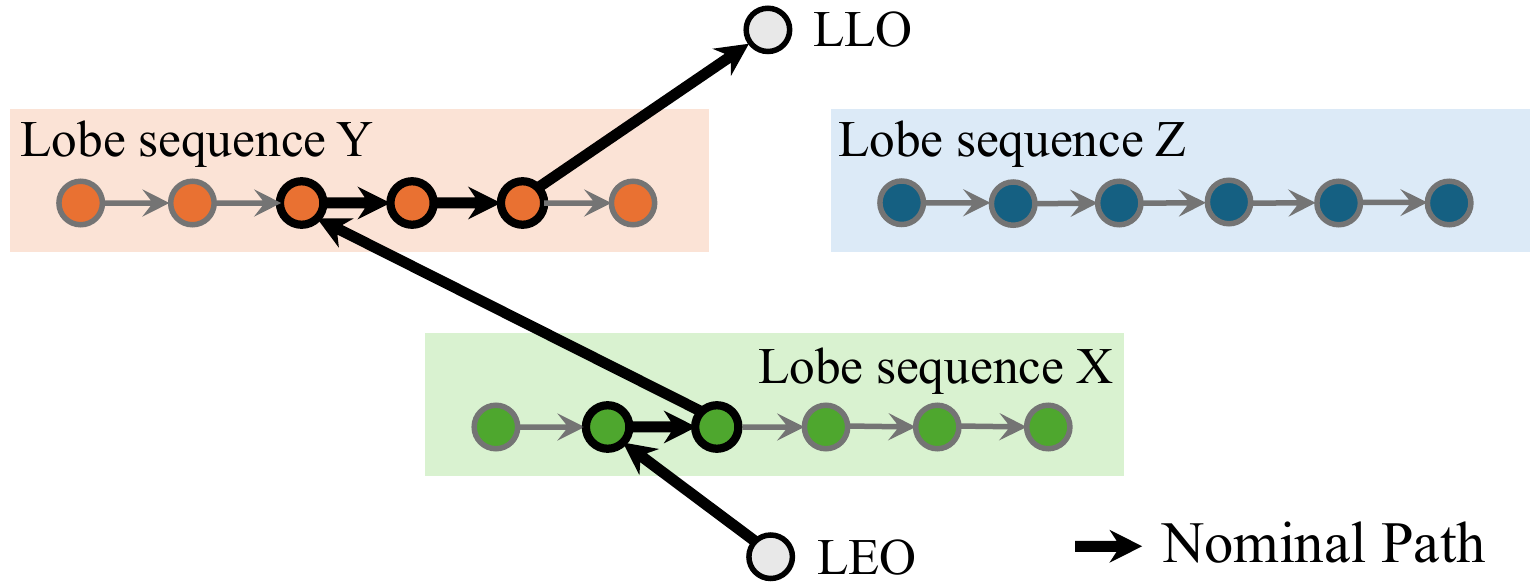}}
 \caption{Schematic nominal path from LEO to LLO on the aware graph.}
 \label{fig:graph_schematic}
\end{figure}

In the first case, we extend each graph to LEO at altitude $167$ km and LLO at altitude $100$ km.
The Earth and Moon radii are $6371.0$ km and $1737.4$ km.
We sample 120 equally spaced phase angles on each circular orbit.
We retain phases with usable connection arcs. A tangential departure impulse sets $C_J=3.16$; a tangential arrival impulse matches the circular LLO velocity.
We construct departure arcs by propagating forward from LEO and arrival arcs by propagating backward from LLO.
Each propagation spans $2\pi$ nondimensional time units.
In both the aware and unaware graphs, these arcs connect to sequences A--H at position intersections.
Each boundary edge includes both the connection impulse and the impulse at the circular orbit.
Figure~\ref{fig:graph_schematic} illustrates these connections for a nominal path from LEO to LLO on the aware graph.

In the second case, both boundary orbits have $C_J=3.16$.
We choose a stable 9:2 resonant orbit to avoid starting within the $G_d$ range of the aware nodes.
Its nine Earth periapses define the departure nodes. Their $G_d$ values range from 0.196 to 0.221, close to the lower sampling bound of 0.2 for unaware seeds.
Each departure arc follows the resonant orbit from one Earth periapsis to the next and can connect to a sequence anywhere along the arc.
At arrival, we sample 100 equally spaced phases in time on the planar $L_1$ Lyapunov orbit.
At each phase, we displace the state along the Earth-side stable direction with a nondimensional position offset of $10^{-6}$.
We propagate each manifold seed backward for $2\pi$ time units.
These manifold trajectories serve as arrival arcs.

\subsubsection{Nominal Path Search}
\label{sec:path_search}
For a path $\pi$ between the departure and arrival nodes, the objective is the sum of its edge maneuver costs,
\begin{equation}
 J(\pi)=\sum_{e\in\pi}\Delta V_e.
 \label{eq:path_objective}
\end{equation}
Every path must visit at least two consecutive nodes per sequence and switch sequences at least once. We exclude arcs that intersect Earth or the Moon.
In each graph, Yen's algorithm~\cite{yen1971paths} ranks feasible paths by increasing $J$ using Dijkstra's shortest path algorithm~\cite{dijkstra1959note}.

The nominal cost $\Delta V_{\mathrm{nom}}(\pi)$ includes departure and arrival but not corrections under errors.

\subsection{Trajectory Robustness Evaluation}
\label{sec:trajectory_evaluation}
Position and velocity errors are introduced at the first periapsis visited on the first sequence, as shown in Fig.~\ref{fig:trajectory_evaluation_geometry}.
These errors are drawn independently from the Gaussian distributions in Eq.~\eqref{eq:state_uncertainty}.
We use the navigation uncertainties reported for CAPSTONE in NRHO~\cite{caudill2025navigation} to approximate the initial error scales for both transfers.
The in-plane RMS values in Table~\ref{tab:trajectory_conditions} are obtained by dividing the reported mean $3\sigma$ root-sum-square uncertainties of $1.484$ km and $1.604$ cm/s by three.

At each internal sequence change, the executed maneuver is
\begin{equation}
 \begin{aligned}
 \Delta\boldsymbol{v}_{\mathrm{exe}}
 &=(1+\epsilon_m)\mathcal{R}(\epsilon_\theta)\Delta\boldsymbol{v}_{\mathrm{cmd}},\\
 \epsilon_m&\sim\mathcal{N}(0,\sigma_m^2),\qquad
 \epsilon_\theta\sim\mathcal{N}(0,\sigma_\theta^2),
 \end{aligned}
 \label{eq:execution_uncertainty}
\end{equation}
where $\mathcal{R}$ is the planar rotation matrix.
Errors are independent between maneuvers and independent of the initial state perturbation.

The magnitude and pointing errors use the CAPSTONE stationkeeping assumptions of Thompson et al.~\cite{thompson2022downstream}: 5\% and $3^\circ$ at $3\sigma$, respectively.

\begin{table}[tbp]
 \caption{Trajectory evaluation settings for the aware--unaware comparison.}
 \label{tab:trajectory_conditions}
 \centering
 \begin{tabular}{lr}
  \toprule
  Quantity & Value \\
  \midrule
  Initial position error $\sigma_r$ & $0.495$ km \\
  Initial velocity error $\sigma_v$ & $5.35\times10^{-3}$ m/s \\
  Relative maneuver magnitude error $\sigma_m$ & 0.0167 \\
  Maneuver direction error $\sigma_\theta$ & $1^\circ$ \\
  Trials per trajectory $N_{\mathrm{MC}}$ & 1000 \\
  Additional fuel budget $B$ & 0--50 m/s \\
  \bottomrule
 \end{tabular}
\end{table}

We assume that the spacecraft's true position and velocity are known when computing each correction.
At each sequence change, we intersect the perturbed arc from the exit periapsis to the next periapsis with the nominal arc from the periapsis before entry to the entry node. We choose the intersection requiring the smallest velocity change, apply Eq.~\eqref{eq:execution_uncertainty}, and propagate the resulting state.
For each path, the departure cost and any LLO insertion cost are fixed across trials, and maneuver execution errors are applied only at internal sequence changes.

\begin{widefigure}[tbp]
 \centering
 \includegraphics[width=\WideFigureWidth]{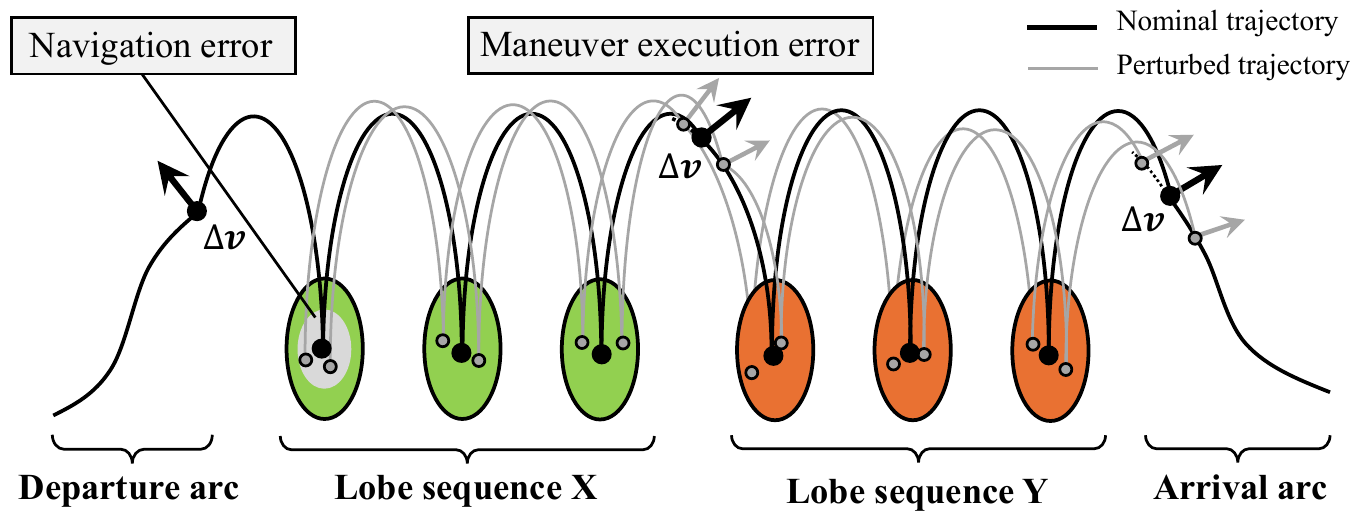}
 \caption{Trajectory robustness evaluation illustrated with two lobe sequences.}
 \label{fig:trajectory_evaluation_geometry}
\end{widefigure}

For trial $n$, $\Delta V_{\mathrm{total}}^{(n)}$ sums all executed impulses, including departure and arrival. We set it to $+\infty$ if a connection fails or the terminal condition is not met. The additional cost is
\begin{equation}
 \Delta V_{\mathrm{add}}^{(n)}=\Delta V_{\mathrm{total}}^{(n)}-\Delta V_{\mathrm{nom}}.
 \label{eq:additional_dv}
\end{equation}
We define trajectory robustness as the probability that the additional maneuver cost does not exceed a budget $B$,
\begin{equation}
 P(B)=\Pr(\Delta V_{\mathrm{add}}\leq B).
 \label{eq:trajectory_robustness}
\end{equation}
Its Monte Carlo estimate is
\begin{equation}
 \widehat P(B)=\frac{1}{N_{\mathrm{MC}}}\sum_{n=1}^{N_{\mathrm{MC}}}
 \boldsymbol{1}\{\Delta V_{\mathrm{add}}^{(n)}\leq B\}.
 \label{eq:trajectory_probability_estimate}
\end{equation}
Only completed trials within budget count as successes. We retain negative additional costs when a perturbed transfer uses less fuel than the nominal path.

Following the fuel-budget approach used for Earth--Moon transfers~\cite{anthony2014fuel}, we also report the additional $\Delta V$ needed for 95\% success,
\begin{equation}
 \Delta V_{\mathrm{add},95}
 =\inf\{b:\Pr(\Delta V_{\mathrm{add}}\leq b)\geq0.95\}.
 \label{eq:additional_dv_quantile}
\end{equation}
Its empirical estimate is the sample at index $\lceil0.95N_{\mathrm{MC}}\rceil$ after sorting all additional costs, including infinities.
Thus, the estimate is infinite if fewer than $\lceil0.95N_{\mathrm{MC}}\rceil$ trials have finite cost.
At fixed $B$, we prefer lower $\Delta V_{\mathrm{nom}}$ and higher $\widehat P(B)$. A path dominates another if it is at least as good on both measures and strictly better on at least one. For the screening analysis, lower $\Delta V_{\mathrm{nom}}$ and lower $\widehat{\Delta V}_{\mathrm{add},95}$ are preferred.
For the aware--unaware comparison, we evaluate the minimum-cost path from the aware graph and from each of the 50 unaware graphs.

\subsection{Geometry-Guided Path Selection}
\label{sec:Q_screening}
We use $Q_1$ to screen candidate paths in the aware graph before evaluating their robustness.
Let $\mathcal{C}(\pi)$ contain the arcs on lobe sequences in an aware path $\pi$. Its lowest arc score (Eq.~\eqref{eq:Q1}) is
\begin{equation}
 q_{\min}(\pi)=\min_{(X,i,j)\in\mathcal{C}(\pi)}Q_1(X,i,j).
 \label{eq:Q_constrained_search}
\end{equation}
The threshold $Q_{\mathrm{th}}$ sets the minimum acceptable $Q_1$ value for each arc on a lobe sequence.
The graph search considers only paths satisfying $q_{\min}(\pi)\geq Q_{\mathrm{th}}$.

Starting at $Q_{\mathrm{th}}=0$, we find the path $\pi$ with the lowest nominal $\Delta V$.
This path remains optimal as the threshold increases up to $q_{\min}(\pi)$.
We then raise $Q_{\mathrm{th}}$ to the smallest available $Q_1$ value above $q_{\min}(\pi)$ and repeat the search.
We evaluate each distinct path by Monte Carlo simulation and compare it with paths ranked by nominal cost without a $Q_1$ threshold.

\subsection{Efficiency and Robustness of Aware and Unaware Transfers}
\label{sec:trajectory_comparison_results}
\subsubsection{LEO to LLO}
Figure~\ref{fig:trajectory_aware_nominal} shows the nominal minimum-cost transfer from the aware graph.
After departure from LEO, the spacecraft follows sequence A from A1 to A14, sequence D from D11 to D14, and sequence H from H9 to H13 before connecting to LLO.
The transfer thus uses three sequences and two sequence changes.
Its total nominal $\Delta V$ is 4142.23 m/s and its flight time is 240.63 days.
The two sequence changes require 20.36 and 27.26 m/s, and the connection to the lunar arrival arc requires 33.69 m/s.

\begin{widefigure}[htbp]
 \centering
 \makebox[\linewidth][c]{%
\begin{minipage}[b]{70mm}
  \centering
  \includegraphics[width=\linewidth]{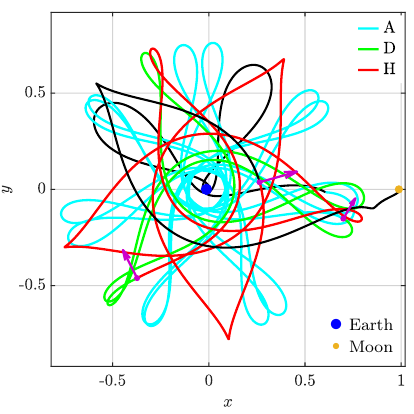}
  \par\smallskip
  {\fontsize{8}{10}\selectfont (a) Trajectory in the rotating Earth--Moon frame\par}
\end{minipage}%
\begin{minipage}[b]{70mm}
  \centering
  \includegraphics[width=\linewidth]{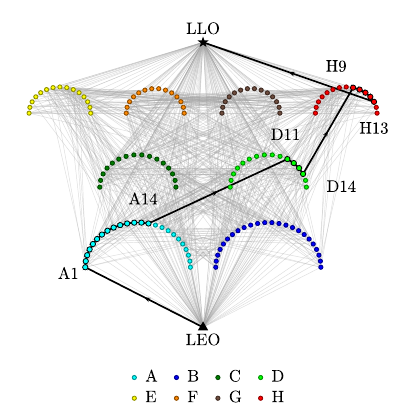}
  \par\smallskip
  {\fontsize{8}{10}\selectfont (b) Path through the aware graph\par}
\end{minipage}%
 }
 \caption{Nominal aware minimum-cost transfer. The magenta arrows in (a) scale with maneuver magnitude.}
 \label{fig:trajectory_aware_nominal}
\end{widefigure}

\begin{figure}[htbp]
 \centering
 \makebox[\SingleFigureWidth][c]{%
\begin{minipage}[t]{0.5\SingleFigureWidth}
  \centering
  \includegraphics[width=\linewidth]{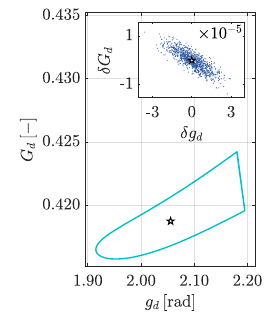}
  \par\smallskip
  {\fontsize{8}{10}\selectfont (a) A1 (First periapsis)\par}
\end{minipage}%
\begin{minipage}[t]{0.5\SingleFigureWidth}
  \centering
  \includegraphics[width=\linewidth]{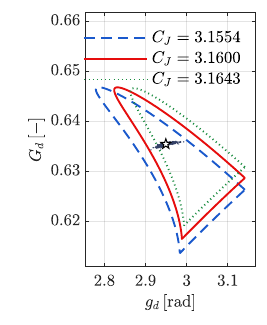}
  \par\smallskip
  {\fontsize{8}{10}\selectfont (b) H13 (Last periapsis)\par}
\end{minipage}%
}
 \caption{Projected Monte Carlo sample clouds for the aware minimum-cost transfer at the first and last periapses. Blue dots show all 1000 samples, and stars mark the nominal points. The boundary in (a) is computed at $C_J=3.16$. Panel (b) compares boundaries at $C_J=3.1554$, 3.16, and 3.1643.}
 \label{fig:trajectory_aware_clouds}
\end{figure}

Figure~\ref{fig:trajectory_aware_clouds} compares the sample clouds at the first and last periapses, A1 and H13.
At both locations, all 1000 projected sample points lie inside the corresponding reference lobe boundary at $C_J=3.16$.
At H13, the sample Jacobi constants range from 3.1554 to 3.1643.
Figure~\ref{fig:trajectory_aware_clouds}(b) also shows the corresponding lobe boundaries computed at these two limits.
The sample with the largest $C_J$ lies inside the boundary at $C_J=3.1643$.
The 16 samples outside this boundary all have $C_J<3.16$ and lie inside both boundaries at $C_J=3.1554$ and 3.16.
These results suggest that the perturbed trajectories still follow lobe transport despite the applied errors. However, lobe membership has not been checked for every sample at its own $C_J$.

Figure~\ref{fig:trajectory_top1_budgets} compares the minimum-cost LEO-to-LLO paths from the aware graph and the 50 unaware graphs.
At an additional budget of $B=10$ m/s, the aware path has an estimated success probability of 77.4\% and dominates 33 of the 50 unaware paths.
Of the remaining 17 unaware paths, six have a lower nominal $\Delta V$ than the aware path but a lower success probability. The other 11 have a higher success probability but a higher nominal $\Delta V$.
Based on the estimated probabilities, the aware path remains nondominated throughout $0\leq B\leq50$ m/s and dominates between 30 and 44 unaware paths at each budget.

\begin{widefigure}[htbp]
 \centering
 \makebox[\linewidth][c]{%
 \begin{minipage}[t]{0.5\WideFigureWidth}
  \centering
  \includegraphics[width=\linewidth]{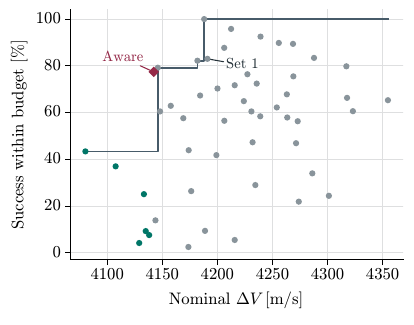}
  \par\smallskip{\fontsize{8}{10}\selectfont (a) Pareto comparison at $B=10$ m/s\par}
 \end{minipage}%
 \begin{minipage}[t]{0.5\WideFigureWidth}
  \centering
  \includegraphics[width=\linewidth]{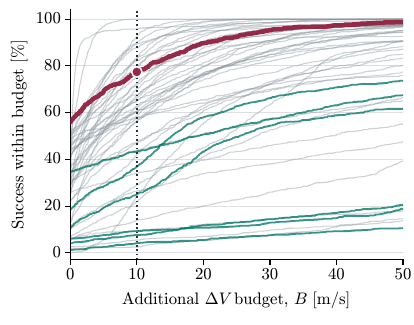}
  \par\smallskip{\fontsize{8}{10}\selectfont (b) Success probability by budget\par}
 \end{minipage}%
 }
 \caption{Minimum-cost LEO-to-LLO paths. Green unaware paths cost less than the aware path (red); the rest are gray. Steps in (a) show the highest unaware success probability within each nominal $\Delta V$ limit.}
 \label{fig:trajectory_top1_budgets}
\end{widefigure}

We examine unaware set~1 because it illustrates the tradeoff at $B=10$ m/s.
Its path completes the transfer within this budget in 83.0\% of trials versus 77.4\% for the aware path, but its nominal $\Delta V$ is 4190.98 m/s, higher by 48.75 m/s.
The estimated additional $\Delta V$ needed for 95\% success is 17.17 m/s for set~1 and 29.28 m/s for the aware path.
The set~1 path follows A2--A16, D6--D7, and F1--F11 over 250.58 days.

\begin{figure}[htbp]
 \centering
 \includegraphics[width=\SingleFigureWidth]{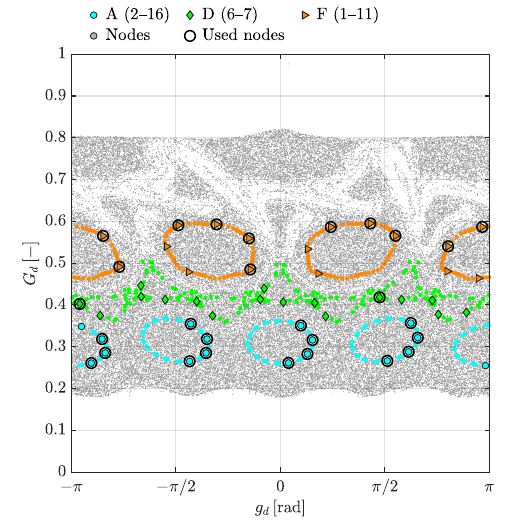}
 \caption{Periapsis Poincar\'e map for sequences A, D, and F of unaware set~1. Small colored dots show 100 forward and 100 backward returns from the central node (index 9) of each sequence.}
 \label{fig:trajectory_unaware1_returns}
\end{figure}

Figure~\ref{fig:trajectory_unaware1_returns} shows that the returns for sequences A and F trace nearly closed curves around resonant islands.
The transfer spends 94.88 days on the A arc and 96.40 days on the F arc, but only 7.69 days on D6--D7.
The two D nodes lie inside the retained aware lobes B21 and B22.

Long coasts near resonant islands may help explain the high success probability of set~1. The aware path instead uses lobe transport in the chaotic region at lower nominal cost.
\draftclearpage

\subsubsection{9:2 Resonant Orbit to the $L_1$ Lyapunov Manifold}
Figure~\ref{fig:res92_nominal} shows the minimum-cost aware transfer from the 9:2 resonant orbit to the stable manifold of the $L_1$ Lyapunov orbit.
The path follows A7--A17, D4--D11, and F2--F10 before joining the manifold.
The total nominal $\Delta V$ is 395.97 m/s.
The flight time from the departure periapsis to the end of the arrival arc is 276.53 days.
The departure maneuver requires 325.50 m/s. The switch from A to D requires 31.50 m/s, and the switch from D to F requires 17.12 m/s. The final connection to the manifold requires 21.85 m/s.

\begin{widefigure}[tbp]
 \centering
 \makebox[\linewidth][c]{%
\begin{minipage}[b]{70mm}
  \centering
  \includegraphics[width=\linewidth]{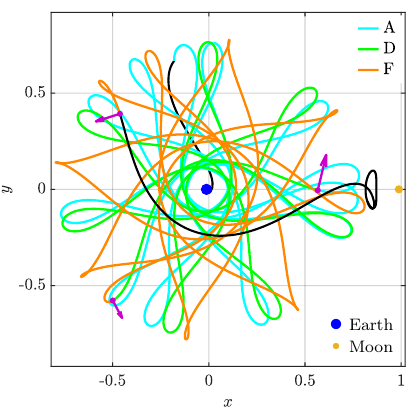}
  \par\smallskip
  {\fontsize{8}{10}\selectfont (a) Trajectory in the rotating Earth--Moon frame\par}
\end{minipage}%
\begin{minipage}[b]{70mm}
  \centering
  \includegraphics[width=\linewidth]{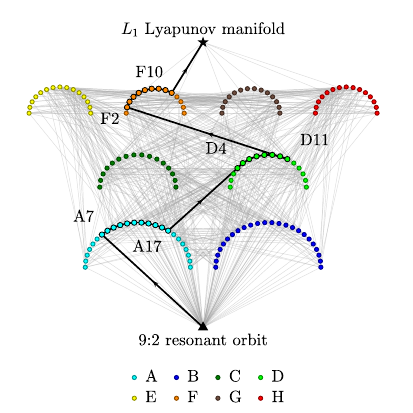}
  \par\smallskip
  {\fontsize{8}{10}\selectfont (b) Path through the aware graph\par}
\end{minipage}%
 }
 \caption{Minimum-cost aware transfer from the 9:2 resonant orbit to the Earth-side stable manifold of the $L_1$ Lyapunov orbit. Magenta arrows scale with maneuver magnitude.}
 \label{fig:res92_nominal}
\end{widefigure}

Figure~\ref{fig:res92_budgets} compares the aware path with the 50 unaware paths.
At $B=10$ m/s, the aware path has an estimated success probability of 93.0\% and dominates 35 of the 50 unaware paths.
Eight unaware paths have a lower nominal $\Delta V$ than the aware path. Of these, only set~32 also has a higher estimated success probability.
At each budget from 0 to 50 m/s, the aware path dominates 34 to 42 unaware paths, but one or two unaware paths dominate it.
The aware path therefore outperforms most unaware paths on both measures but does not lie on the observed Pareto front.

\begin{widefigure}[tbp]
 \centering
 \makebox[\linewidth][c]{%
 \begin{minipage}[t]{0.5\WideFigureWidth}
  \centering
  \includegraphics[width=\linewidth]{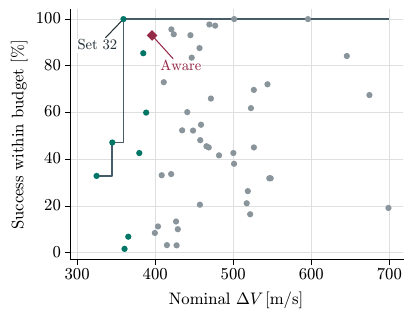}
  \par\smallskip{\fontsize{8}{10}\selectfont (a) Pareto comparison at $B=10$ m/s\par}
 \end{minipage}%
 \begin{minipage}[t]{0.5\WideFigureWidth}
  \centering
  \includegraphics[width=\linewidth]{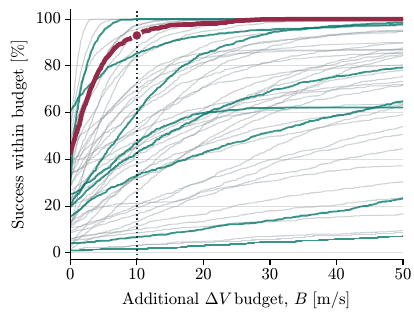}
  \par\smallskip{\fontsize{8}{10}\selectfont (b) Success probability by budget\par}
 \end{minipage}%
 }
 \caption{Minimum-cost paths from the 9:2 resonant orbit to the $L_1$ Lyapunov manifold. Colors and the step line follow Fig.~\ref{fig:trajectory_top1_budgets}.}
 \label{fig:res92_budgets}
\end{widefigure}

The set~32 transfer takes 253.17 days and has a nominal $\Delta V$ of 359.35 m/s. The transfer succeeds within an additional budget of 10 m/s in 100\% of trials.

The G segment accounts for ten of the 26 sequence nodes on the minimum-cost path of set~32.
Although set~32 was generated without lobe information, all ten G nodes lie in successive aware lobes, from G2 in F1 to G11 in F10.
Following this lobe sequence may contribute to the high success probability of set~32 at $B=10$ m/s.

\subsection{Tradeoffs Obtained by Geometric Screening}
\label{sec:trajectory_screening_results}
\subsubsection{LEO to LLO}
\begin{figure}[htbp]
 \centering
 \includegraphics[width=\SingleFigureWidth]{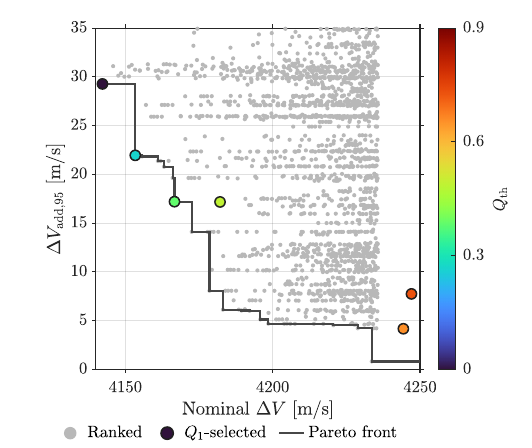}
 \caption{Geometric screening for the transfer from LEO to LLO.}
 \label{fig:trajectory_Q1_dv95}
\end{figure}

We vary the $Q_1$ threshold and select the path with the lowest nominal $\Delta V$ at each step. For comparison, we take the first 10\,000 paths ranked by nominal $\Delta V$ without screening.
Figure~\ref{fig:trajectory_Q1_dv95} compares paths selected with and without $Q_1$ screening in terms of nominal $\Delta V$ and the additional $\Delta V$ required for 95\% success.

Several threshold increases select transfers with a smaller additional-fuel requirement at a larger nominal cost.
Starting from the minimum-cost path in the unrestricted graph, the first two path changes reduce $\widehat{\Delta V}_{\mathrm{add},95}$ from 29.28 to 21.96 and then 17.21 m/s.
The smallest value in the sweep, 4.18 m/s, occurs for $0.594<Q_{\mathrm{th}}\leq0.730$.
Its nominal $\Delta V$ is 4244.35 m/s, or 102.12 m/s more than that of the minimum-cost path in the unrestricted graph.
This candidate illustrates a tradeoff between nominal fuel consumption and the additional fuel needed under errors.

However, the robustness improvement is not monotonic.
Above $Q_{\mathrm{th}}=0.730$, all remaining candidates also have both a larger nominal $\Delta V$ and a larger additional-fuel requirement than the candidate selected just below this threshold.
Increasing the threshold cannot lower the minimum nominal graph cost because the set of possible paths shrinks.

Comparison with the reference paths in Fig.~\ref{fig:trajectory_Q1_dv95} shows the limits of geometric screening.
The minimum-cost path in the unrestricted graph and the next two threshold-selected paths are nondominated in the plotted set.
Some more restrictive choices are dominated by reference paths with both a smaller nominal $\Delta V$ and a smaller additional-fuel requirement.

We compare the number of paths evaluated before reaching the same robustness target.
Each target is the estimated $\Delta V_{\mathrm{add},95}$ of a transfer selected with the $Q_1$ restriction.
Without the restriction, paths are evaluated in increasing order of nominal $\Delta V$ until this estimate first falls at or below the target.
The same Monte Carlo result is used for any path shared by the two methods.
Both counts include all preceding path evaluations.
For the first three selected transfers, the robustness targets are reached after evaluating one, two, and three paths with the restriction, compared with one, 10, and 47 paths without it.
For the fifth selected transfer, the target is 4.18 m/s.
Reaching this target requires five path evaluations with the restriction and 8871 without it.
Its nominal $\Delta V$ is 4244.35 m/s, which is 10.7 m/s higher than that of the first path reaching the target without the restriction.

\subsubsection{9:2 Resonant Orbit to the $L_1$ Lyapunov Manifold}
\begin{figure}[tbp]
 \centering
 \includegraphics[width=\SingleFigureWidth]{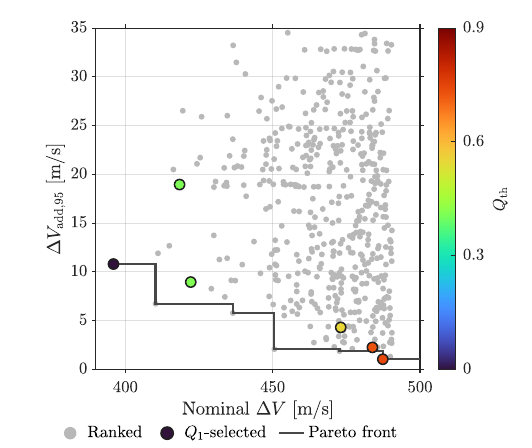}
 \caption{Geometric screening for the transfer from the 9:2 resonant orbit to the stable manifold of the $L_1$ Lyapunov orbit.}
 \label{fig:res92_screening}
\end{figure}

Figure~\ref{fig:res92_screening} compares six paths selected using the $Q_1$ threshold with the 1200 paths of lowest nominal $\Delta V$ without screening.
The first and sixth selected paths are nondominated among the 1200 evaluated paths.
Compared with the first path, the sixth reduces the estimated additional $\Delta V$ required for 95\% success from 10.81 to 1.05 m/s, but increases nominal $\Delta V$ from 395.97 to 487.38 m/s.
The second path, however, costs more than the first on both measures, with a nominal $\Delta V$ of 418.41 m/s and an estimated additional $\Delta V$ of 18.96 m/s.

The third through sixth paths selected by screening provide four robustness targets. Without screening, a search in order of increasing nominal $\Delta V$ first reaches the same or a lower estimated $\Delta V_{\mathrm{add},95}$ after 5, 157, 157, and 1060 path evaluations, respectively.

In both transfer cases, geometric screening identifies paths that require less additional $\Delta V$ for 95\% success at a higher nominal $\Delta V$.
Screening reaches some robustness targets with fewer path evaluations than a search in order of increasing nominal $\Delta V$.
However, raising the $Q_1$ threshold sometimes increases both nominal and additional $\Delta V$.

\section{Conclusions}
We have developed and applied a framework for assessing the robustness of cislunar transfers designed using lobe dynamics.
In the planar Earth--Moon circular restricted three-body problem, we compare the maneuver costs of lobe-aware and lobe-unaware designs under small errors.
The comparison covers both individual ballistic arcs and complete transfers.
For individual ballistic arcs, the aware set shows no advantage over the unaware sets in average local robustness.
However, its mean within-sequence variance exceeds that of 39 of the 50 unaware sets, indicating that robustness depends strongly on the entry and exit nodes.
The geometric descriptor $Q_1$, which combines the endpoint margins relative to the largest margin along an arc, has a mean Spearman correlation of 0.743 with local robustness across eight sequences and nine evaluation conditions.
It has the highest mean correlation among the seven descriptors in every condition.

For complete transfers, we consider two cases, one from LEO to LLO and the other from a stable 9:2 resonant orbit to the stable manifold of an $L_1$ Lyapunov orbit.
In the LEO-to-LLO case, none of the 50 unaware paths dominates the minimum-cost aware path at any additional $\Delta V$ budget examined from 0 to 50 m/s.
In the resonant-orbit case, only one or two of the 50 unaware paths dominate the aware path at each budget.
In both cases, selecting arcs using lobe information yields a transfer that balances nominal $\Delta V$ and the probability of success within the correction budget.

Restricting the aware graph using $Q_1$ also produces transfers with different balances between nominal fuel consumption and robustness.
At a higher nominal $\Delta V$, the estimated additional $\Delta V$ required for 95\% success falls from 29.28 to 4.18 m/s for the LEO-to-LLO transfer and from 10.81 to 1.05 m/s for the resonant-orbit transfer.
Geometric screening reduces the number of candidate transfers evaluated to reach some robustness targets, although the computational time reduction remains to be measured under matching conditions.
Increasing the threshold does not always improve robustness, and some selected transfers are dominated by candidates from the search without screening.

These results show that using lobes alone does not ensure high robustness for every ballistic arc.
Lobe geometry nevertheless helps identify arcs with higher robustness and guides their selection for transfer design.
This study quantifies the performance of lobe-based designs in terms of the fuel required under small errors and shows how geometric information can guide the choice between nominal fuel consumption and robustness.
The descriptor $Q_1$ serves as a screening criterion rather than a guarantee of success probability or Pareto optimality.
The selected trajectories therefore still require robustness evaluation.

For spacecraft with limited propulsion capability, transfer design must account for both nominal maneuvers and the additional fuel required under uncertainty.
The proposed approach provides a way to generate and select initial transfer candidates with both requirements in mind.
It may therefore support the design of low-energy transfers for cislunar missions, including those using small spacecraft.
Further work should evaluate these candidates in higher-fidelity dynamical models and under mission-specific navigation and maneuver conditions.

\section*{Acknowledgements}
The first author is supported by the World-leading Innovative Graduate Study Program Co-designing Future Society (WINGS-CFS), The University of Tokyo.

\section*{Declaration of generative AI and AI-assisted technologies in the manuscript preparation process}
During manuscript preparation, the authors used ChatGPT and Codex (OpenAI) to improve the clarity, readability, and organization of the manuscript.
The authors carefully reviewed and revised the AI-assisted text and assume full responsibility for the final content of the article.
\draftclearpage

\bibliographystyle{elsarticle-num}
\bibliography{references}
\end{document}